\documentclass[aps,pre,reprint,amsmath,amssymb,superscriptaddress,floatfix]{revtex4-2}
\usepackage{graphicx}
\usepackage{bm}
\usepackage[hidelinks]{hyperref}
\hypersetup{pdftitle={Quadrupolar electrodeformation as a probe of membrane viscosities at coincident relaxation rates},
 pdfauthor={Mengren Wu, Zijian Liu, Julian Olszewski, Jie Xu}}
\newcommand{\tr}{\operatorname{tr}}
\newcommand{\dev}{\operatorname{dev}}
\newcommand{\Cah}{\mathrm{Ca}_E}
\newcommand{\datadoi}{\href{https://doi.org/10.5281/zenodo.25724796}{https://doi.org/\allowbreak
 10.5281/\allowbreak zenodo.25724796}}
\begin{document}

\title{Quadrupolar electrodeformation as a probe of\\
membrane viscosities at coincident relaxation rates}

\author{Mengren~Wu}
\email{mwu01@stanford.edu}
\affiliation{Department of Mechanical Engineering, Stanford University, Stanford, California 94305, USA}
\author{Zijian~Liu}
\affiliation{Department of Mechanical and Industrial Engineering,
University of Illinois Chicago, Chicago, Illinois 60607, USA}
\author{Julian~Olszewski}
\affiliation{Department of Mechanical and Industrial Engineering,
University of Illinois Chicago, Chicago, Illinois 60607, USA}
\author{Jie~Xu}
\affiliation{Department of Mechanical and Industrial Engineering,
University of Illinois Chicago, Chicago, Illinois 60607, USA}

\begin{abstract}
The shear and dilatational surface viscosities of a capsule membrane set two
relaxation rates that coincide for a homogeneous incompressible viscoelastic
sheet. Near coincidence, one shape mode constrains only one combination of
the viscosities to first order. We show theoretically how to distinguish them when the
elastic moduli are known. A quadrupolar electric field drives modes of
degrees two and four at the same modulation frequency. For normal traction without
tension or liquid resistance, the apparent rate of each mode is a weighted
geometric mean of the membrane rates to first order. The weights differ
between modes, preserving first-order sensitivity to the viscosity ratio.
When the area modulus is three times the shear modulus, the apparent rates
differ by only about 5\% of the difference between the membrane rates.
In the conduction limit, tangential traction equalizes the weights along
a curve in the plane of conductivity and permittivity ratios. The pair loses
first-order sensitivity on this curve regardless of the modulus ratio.
The dielectric limit avoids this loss when the permittivities differ.
For an oil-filled capsule of radius 100~$\mu$m in water, we generate synthetic
spectra including liquid resistance. A calibrated load ratio allows us to fit
tension and both viscosities jointly. At coincidence, 1~nm amplitude noise gives a
standard deviation of 0.07 in the logarithm of the fitted rate ratio.
In a separate calculation, extrapolation from two field strengths reduces
the bias from finite deformation. These predictions await experimental test.
\end{abstract}

\maketitle

\brokenpenalty=10000
\clubpenalty=10000
\widowpenalty=10000

\section{Introduction}\label{sec:intro}

Microcapsules enclose a liquid core in a thin membrane and are used for controlled
release in medicine, cosmetics, and food. The mechanics of the membrane governs how they
deform and break in flow~\cite{BarthesBiesel2016}. An isotropic membrane dissipates energy
in two ways: its surface shear viscosity resists changes of shape at constant area, and
its surface dilatational viscosity resists changes of area~\cite{Scriven1960}. Together
with the shear and area moduli, the two viscosities set two relaxation rates. Membrane
viscosity alters the deformation and dynamics of capsules in simulated shear
flow~\cite{Yazdani2013}. The relative magnitude of the two viscosities is rarely known,
and an early theory set them equal for lack of data~\cite{BarthesBieselSgaier1985}.

A homogeneous sheet provides a natural reference. In a thin layer of an incompressible
viscoelastic solid, the ratio of the area modulus to the shear modulus and the ratio of the
dilatational to the shear viscosity both equal three, so the two relaxation rates coincide. A
measured departure from coincidence would show that the membrane does not behave as such a
sheet. The measurement is hardest at the reference state itself. When the two rates are
close, the response of one deformation mode is nearly a single relaxation, and a small
difference between the rates changes the form of this response only at second order.
Similar losses of sensitivity are known from fitting sums of exponentials with nearly
equal exponents~\cite{Akinshin2021,KatzDiabBatenkov2024}.

A second observable can separate the two viscosities. For high membrane viscosity,
theory shows that steady deformation and orientation in shear flow together
determine both viscosities if the elastic law is known~\cite{RegazziLeonetti2026}.
Olszewski \textit{et al.}~\cite{Olszewski2026} showed that two releases from
independently prepared radial and tangential displacements retain first-order
sensitivity at coincidence. Their method requires a known signed ratio of
initial amplitudes and calibrated relative gain and timing. Can two shape
modes driven by the same field retain this sensitivity?

Electric fields deform capsules and vesicles without contact. In a uniform
field, the leading deformation has spherical-harmonic degree two. Its steady
amplitude gives the elastic modulus of a capsule membrane~\cite{Karyappa2014},
and numerical solutions extend the analysis to large deformation~\cite{DasThaokar2018}.
Thaokar derived the response to an alternating field for a viscoelastic capsule
with one surface viscosity~\cite{Thaokar2016}. Experiments on albumin capsules
have used oscillating fields between 10~Hz and 1~kHz~\cite{PuriThaokar2023}.
For vesicles, the transient deformation in a field gives the membrane shear
viscosity~\cite{Faizi2022}. Several modes of thermal shape fluctuations reveal
dissipation by membrane viscosity~\cite{Faizi2024} and by friction between the
monolayers~\cite{Arriaga2010}.

Nganguia \textit{et al.}~\cite{Nganguia2023} calculated how surface shear and
dilatational viscosities affect the electrodeformation of a prolate viscous
drop. For a vesicle, Sinha and Thaokar~\cite{SinhaThaokar2019} showed that a
quadrupolar field excites shape modes of degrees two and four.

Here we show how these two modes can distinguish the viscosities of a
capsule membrane. One modulated quadrupolar field drives both modes, so
the same sequence of images can yield both amplitudes at each modulation
frequency. Under normal traction without tension or liquid resistance,
the two modes weight shear differently. The difference between their
apparent rates then reveals which membrane rate is larger near coincidence.
We derive the electrical conditions under which tangential traction
equalizes the weights and this test fails. For unknown tension we fit
both spectra jointly using independently known elastic moduli and a
calibrated load ratio.

Section~\ref{sec:model} gives the membrane response and the electric load.
Section~\ref{sec:theory} derives the sensitivity and calibration requirements.
Sections~\ref{sec:example}--\ref{sec:recovery} examine an oil-filled capsule in water,
finite deformation, and recovery from synthetic records. The Supplemental
Material~\cite{SM} contains derivations, fitting procedures, and numerical checks.

\begin{figure*}[!tb]
\includegraphics[width=\textwidth]{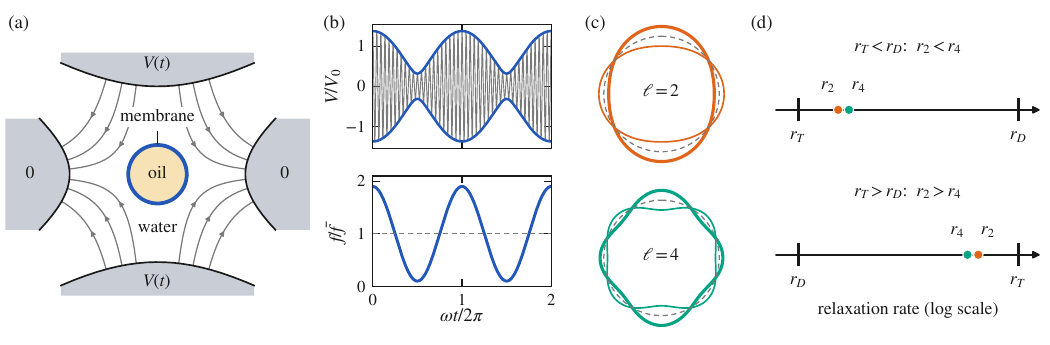}
\caption{Principle of the paired measurement. (a) Meridional section of a capsule
at the center of an axisymmetric quadrupolar field; field lines are gray.
(b) Amplitude-modulated carrier voltage (top) and the resulting electric load
relative to its mean (bottom) for a modulation depth of 0.9. (c) Shapes of degrees
two and four at opposite phases, with exaggerated amplitude. (d) Apparent rates
$r_2$ and $r_4$ of the two degrees between the membrane rates $r_T$ and $r_D$ for
$c=3$ and both orders of the membrane rates, without tension and liquid resistance.}
\label{fig:setup}
\end{figure*}

\section{Model}\label{sec:model}

\subsection{Membrane response}

We consider a spherical capsule of radius $a$. Its thin membrane separates two
incompressible Newtonian liquids and carries the tension
\begin{equation}
\begin{split}
 \bm T={}&T_0\bm P+2G_s\dev\bm e+K_A\tr(\bm e)\bm P\\
 &+2\mu_s\dev\dot{\bm e}+\mu_s'\tr(\dot{\bm e})\bm P,
\end{split}
\label{eq:law}
\end{equation}
where $\bm e$ is the surface strain, $\bm P$ the surface projector, and $\dev$ the
deviatoric part. The elastic coefficients are the surface shear modulus $G_s$ and
the area modulus $K_A$. The viscous coefficients are the surface shear viscosity
$\mu_s$ and the surface dilatational viscosity $\mu_s'$. The undeformed membrane
can carry an isotropic tension $T_0$, for example from the interfacial tension
between the two liquids. Without it, Eq.~\eqref{eq:law} is the Kelvin--Voigt law
used for capsules in shear flow~\cite{BarthesBieselSgaier1985}. The two relaxation
rates of the membrane are
\begin{equation}
 r_T=\frac{G_s}{\mu_s},\qquad r_D=\frac{K_A}{\mu_s'}.
\label{eq:rates}
\end{equation}
We call $r_D/r_T$ the rate ratio and $c=K_A/G_s$ the modulus ratio. A homogeneous
incompressible sheet has $c=3$ and a rate ratio of one. The surface Poisson ratio
of $0.4\pm0.1$ reported for albumin capsules~\cite{deLoubens2015} corresponds to
$c=7/3$ within a range from 1.9 to 3. If the two viscosities are equal, the rate
ratio equals $c$.

A small axisymmetric deformation is the sum of radial displacements
$q_\ell Y_{\ell0}$ with unit-normalized spherical harmonics of degree $\ell$. Let a
normal traction with the component $f_\ell Y_{\ell0}$ oscillate at the angular
frequency $\omega$. In the absence of liquid resistance, the membrane responds
according to
\begin{equation}
 \frac{a^2f_\ell}{q_\ell}=\frac{4}{s_\ell/G^*+1/K^*}+(\ell-1)(\ell+2)\,T_0,
\label{eq:response}
\end{equation}
with $G^*=G_s+i\omega\mu_s$, $K^*=K_A+i\omega\mu_s'$, and
$s_\ell=\ell(\ell+1)/[(\ell-1)(\ell+2)]$.
Laplace's law explains the two compliances in Eq.~\eqref{eq:response}. Without the
tension $T_0$, a normal load changes the isotropic tension by $af_\ell/2$ in every
degree, so the change of area contributes equally in every degree. The accompanying
shear strain depends on the degree through $s_\ell$, which decreases from $3/2$ in
degree two to $10/9$ in degree four. This difference makes the pair of degrees
informative.

The viscous resistance of the liquids couples the radial and tangential motions of the
membrane~\cite{KuriabovaLevine2008}, and their inertia adds to it. We include both for each
degree through the resistance matrix of unsteady Stokes flow inside and outside the
capsule~\cite{SM}.

\subsection{Electric load}

The capsule sits at the center of an axisymmetric quadrupolar field with the
undisturbed potential $-E_0a(r/a)^2P_2(\cos\theta)$ [Fig.~\ref{fig:setup}(a)]. Both
liquids are leaky dielectrics~\cite{MelcherTaylor1969,Saville1997}. The core has
$S$ times the permittivity and $R$ times the conductivity of the outer liquid. The
traction is quadratic in the field and therefore has components of degree zero,
two, and four. The pressure of the core balances degree zero.

The applied voltage is an amplitude-modulated carrier,
$V_0(1+m\cos\omega t)^{1/2}\cos\omega_ct$, with $\omega_c$ far above both the
membrane rates and the highest modulation frequency. For modulation depth $m$ of
order unity we retain the traction averaged over one carrier period, which is $\bar f_\ell(1+m\cos\omega t)$ [Fig.~\ref{fig:setup}(b)]. In the
high-frequency dielectric limit, the interfacial charge is negligible and the
traction is normal to an electrically transparent membrane,
with the components~\cite{SM}
\begin{equation}
\begin{aligned}
 \bar f_2&=-\frac{5\sqrt{5\pi}}{7}\,\varepsilon_{\rm out}E_0^2\,
 \frac{(1-S)(3+4S)}{(3+2S)^2},\\
 \bar f_4&=\frac{60\sqrt{\pi}}{7}\,\varepsilon_{\rm out}E_0^2\,
 \frac{(1-S)^2}{(3+2S)^2}.
\end{aligned}
\label{eq:loads}
\end{equation}
Here $\varepsilon_{\rm out}$ is the permittivity of the outer liquid, and $E_0$ is the
amplitude of a steady carrier with the same mean load. The load ratio of the two
degrees depends on the permittivities alone for $S\ne1$,
\begin{equation}
 \frac{\bar f_2}{\bar f_4}=-\frac{\sqrt5}{12}\,\frac{3+4S}{1-S}.
\label{eq:loadratio}
\end{equation}
The electric capillary number $\Cah=\varepsilon_{\rm out}E_0^2a/G_s$ measures the
strength of the load. Both degrees respond at the same frequency $\omega$, and the
same images yield both amplitudes [Fig.~\ref{fig:setup}(c)].

\section{Two degrees near coincidence}\label{sec:theory}

We neglect liquid resistance unless stated otherwise. Tension is zero until
Sec.~\ref{sec:tension}.

\subsection{One degree}

The response of one degree to a normal load is a sum of two relaxations with the rates of
Eq.~\eqref{eq:rates},
\begin{equation}
\begin{aligned}
 \frac{q_\ell(\omega)}{q_\ell(0)}&=\frac{p_\ell}{1+i\omega/r_T}
 +\frac{1-p_\ell}{1+i\omega/r_D},\\
 p_\ell&=\frac{c\,s_\ell}{1+c\,s_\ell}.
\end{aligned}
\label{eq:two}
\end{equation}
Here $q_\ell(0)$ is the low-frequency limit of the oscillating amplitude. We call $p_\ell$ the
shear share. It is the fraction of the static compliance that
comes from shear: $9/11$ in degree two and $10/13$ in degree four for $c=3$. An
expansion of Eq.~\eqref{eq:two} for a rate ratio near one shows that, to first order,
the sum equals one relaxation with the apparent rate
\begin{equation}
 \ln r_\ell=p_\ell\ln r_T+(1-p_\ell)\ln r_D.
\label{eq:apparent}
\end{equation}
The apparent rate is a weighted geometric mean of the two membrane rates. The rate
ratio changes the form of the spectrum only at second order in its logarithm, and
the order first enters at third order unless $p_\ell=1/2$, when interchanging
the rates leaves the spectrum unchanged. Near coincidence one degree
thus supplies two numbers, an amplitude and an apparent rate, and neither separates
the viscosities. A known load does not help, since a small change of either viscosity
alters the spectrum by the same function of frequency.

Two consequences follow for a fit. The error of the rate ratio decreases only as
the square root of the noise at coincidence. The order is also ambiguous. For a
rate ratio of 1.25, a second solution with the ratio 0.80 reproduces the spectrum
of degree two with a relative misfit of only $2\times10^{-4}$.

\begin{figure}[!tb]
\includegraphics[width=\columnwidth]{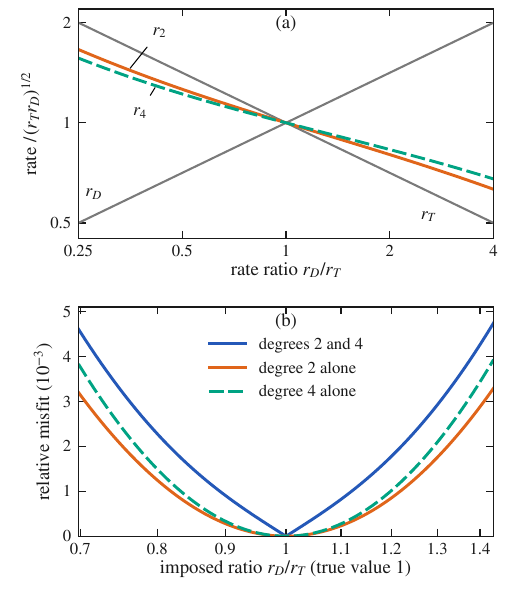}
\caption{Sensitivity of one and two degrees to the rate ratio for $c=3$ and a normal
load, without liquids and tension. (a) Apparent rates $r_2$ and $r_4$ of the single
relaxation that fits each degree best over the sampled band, and the membrane rates (gray). (b)
Smallest misfit of coincident spectra when the rate ratio is held at an imposed
value, with one free amplitude per degree. The misfit is the norm of the complex residual
divided by the norm of the spectra, and the loads are those on an oil core in water.}
\label{fig:rates}
\end{figure}

\subsection{Two degrees}

Each degree has its own shear share. By Eq.~\eqref{eq:apparent}, the two apparent rates
differ to first order by
\begin{equation}
 \ln\frac{r_2}{r_4}=-(p_2-p_4)\ln\frac{r_D}{r_T}.
\label{eq:difference}
\end{equation}
The two apparent rates are equal when the membrane rates coincide. Degree two is
the slower one if shear relaxes more slowly than area, and the faster one in the
opposite case [Figs.~\ref{fig:setup}(d) and \ref{fig:rates}(a)]. For a pair of
spectra the misfit of an incorrect rate ratio therefore grows linearly from
coincidence, whereas it grows quadratically for one degree
[Fig.~\ref{fig:rates}(b)].

The coefficient in Eq.~\eqref{eq:difference} is small. For a normal load,
\begin{equation}
 p_2-p_4=\frac{7c}{(3c+2)(10c+9)},
\label{eq:dp}
\end{equation}
which is 0.049 at $c=3$ and never exceeds 0.075. For $c=3$, a 10\% difference between the
membrane rates thus separates the apparent rates by 0.5\%. The error gain $\Gamma$
measures the resulting amplification of noise. It is the standard deviation of
$\ln(r_D/r_T)$ divided by that of the logarithm of the rate of a single relaxation
with the same noise and the low-frequency amplitude $(A_2^2+A_4^2)^{1/2}$, where $A_\ell$
is the low-frequency amplitude of degree $\ell$. At coincidence, with a free amplitude
per degree and independent noise of equal variance,
\begin{equation}
 \Gamma=\frac{A_2^2+A_4^2}{|A_2A_4|\,|p_2-p_4|}.
\label{eq:gain}
\end{equation}
Equations~\eqref{eq:dp} and \eqref{eq:gain} give a gain of 43 for an oil core in water
with $c=3$. The gain increases in proportion to $c$ in the limit $c\gg 1$ [Fig.~\ref{fig:gain}(b)]. The method is therefore suited to membranes whose area and
shear moduli are of similar magnitude.

\subsection{When the two modes lose sensitivity}

\begin{figure}[!tb]
\includegraphics[width=\columnwidth]{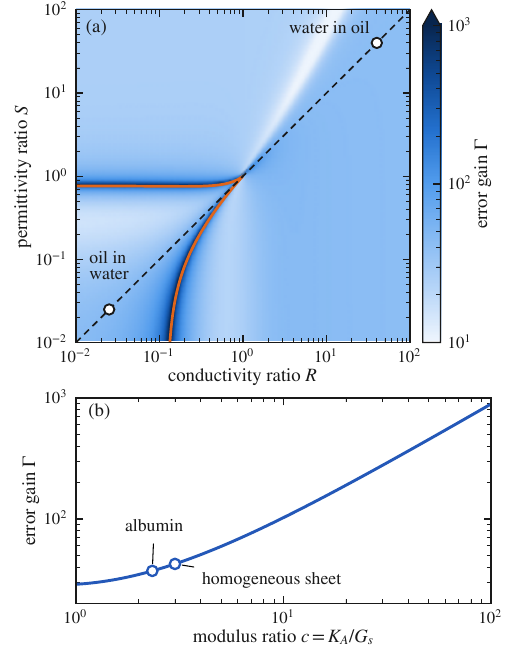}
\caption{Error gain of the paired measurement at coincidence. (a) Dependence on the
electric properties for a carrier below charge relaxation and $c=3$. The gain
diverges on the solid curve, where the two shear shares are equal. The dielectric limit
corresponds to the dashed line $R=S$. Circles mark oil in water
($S=1/40$) and water in oil ($S=40$). (b) Dependence on the modulus ratio for the
normal load on an oil core in water. Circles mark albumin membranes ($c=7/3$) and a
homogeneous incompressible sheet ($c=3$).}
\label{fig:gain}
\end{figure}

Tangential traction changes the shear share $p_\ell$ of each mode. When
$p_2=p_4$, Eq.~\eqref{eq:difference} loses its linear term and the gain
in Eq.~\eqref{eq:gain} diverges. In the conduction limit, the equality defines
a curve in the plane of the conductivity ratio $R$ and permittivity ratio $S$
[Fig.~\ref{fig:gain}(a)]. The modulus ratio $c$ cancels from this condition,
so the same curve applies to all positive $c$. The Supplemental Material
gives its equation~\cite{SM}.

The dielectric limit avoids this failure for $S\ne1$. Its loads,
Eq.~\eqref{eq:loads}, equal the conduction loads at $R=S$. This line meets the curve only at
$R=S=1$, where the two liquids are electrically identical and the load vanishes. For $c=3$
the gain stays between 40 and 44 when the permittivity ratio is below 0.3 or above 5.

\subsection{Tension and load ratio}\label{sec:tension}

A tension $T_0$ stiffens the two degrees by different amounts. At coincidence each
degree still shows one relaxation, but its rate increases by the factor
$1+(\ell-1)(\ell+2)T_0/k_\ell$, where $k_\ell$ is the static value of the first term
in Eq.~\eqref{eq:response}. The effect is stronger in degree four, so a neglected
tension resembles a dilatational rate above the shear rate. For $T_0=0.1G_s$ and $c=3$ the
factors are 1.18 and 1.65, and the difference between the measured rates no longer shows
which membrane rate is larger. For the frequency sweep of Sec.~\ref{sec:example} at coincidence, suppose we set $T_0=0$ in the fit and
allow a free load per degree. With liquid resistance included, a tension of only 0.1\% of $G_s$ lowers
the fitted dilatational viscosity by 7\%. With a fixed load ratio the
bias is only about 0.5\%~\cite{SM}.

At coincidence the two spectra supply two amplitudes and two rates to first
order. With known moduli and zero tension, we can fit both viscosities and both
loads locally. For $c=3$, loads known to 10\% also exclude two distant solutions
with one infinite viscosity~\cite{SM}. If the tension is unknown, we instead
fit it and one common load scale with the two viscosities. This requires the
load ratio. In the static limit the amplitude ratio then determines the tension,
since $(\ell-1)(\ell+2)/k_\ell$ differs between degrees. In the high modulation
frequency limit of Eq.~\eqref{eq:response}, the leading amplitudes depend on
the viscosities and are independent of tension.

The load ratio must be accurate. An error of 0.3\% changes the fitted dilatational
viscosity by 5\% at coincidence in the operating example. Equation~\eqref{eq:loadratio} holds for an ideal
quadrupole. The traction is quadratic in the field, so a 1\% admixture of the next even
multipole already changes the load ratio by 8\%. We therefore propose to measure the
ratio with a bare drop of the core liquid that has the same radius and position
in the field. The drop resists the traction by its interfacial tension alone. In the quasistatic, weak-field limit its amplitudes obey
\begin{equation}
 \frac{q_2}{q_4}=\frac92\,\frac{\bar f_2}{\bar f_4},
\label{eq:drop}
\end{equation}
independently of the interfacial tension. This calibration requires the same
electric traction on drop and capsule. Consider a nonconducting membrane of
capacitance $C_m$ per area on the oil core of Table~\ref{tab:parameters}
($S=1/40$). At 1~MHz, including the electrostatic tension of an incompressible
membrane, the normal load ratio changes by 1.1\% and 0.12\% for
$aC_m/\varepsilon_{\rm out}=1$ and 10. The change is below 0.3\% if
$aC_m/\varepsilon_{\rm out}$ exceeds 4~\cite{SM}. This bound concerns the normal
load alone. A membrane that disturbs the field can also exert tangential forces.

\begin{table}[!tb]
\caption{Parameters of the operating example. Here $\varepsilon_0$ is the vacuum
permittivity. The core does not conduct, and the membrane does not disturb the field.}
\label{tab:parameters}
\begin{ruledtabular}
\begin{tabular}{ll}
Quantity & Value\\
\colrule
Capsule radius $a$ & $100~\mu$m\\
Moduli $G_s$, $K_A$ & $0.03$, $0.09$~N/m\\
Tension $T_0$ & $3$~mN/m\\
Shear viscosity $\mu_s$ & $1\times10^{-3}$~Pa\,s\,m\\
Dilatational viscosity $\mu_s'$, & \\
\quad separated rates ($r_D/r_T=3$) & $1\times10^{-3}$~Pa\,s\,m\\
\quad near coincidence ($r_D/r_T=1.25$) & $2.4\times10^{-3}$~Pa\,s\,m\\
\quad coincidence ($r_D/r_T=1$) & $3\times10^{-3}$~Pa\,s\,m\\
Permittivity, core and water & $2\varepsilon_0$, $80\varepsilon_0$\\
Viscosity, core and water & $3$, $1$~mPa\,s\\
Density, core and water & $990$, $1000$~kg/m$^3$\\
Conductivity of the water & $10^{-4}$~S/m\\
Capillary number $\Cah$, field $E_0$ & $0.01$, $65$~kV/m\\
Carrier frequency $\omega_c/2\pi$ & $1$~MHz\\
Modulation frequency $\omega/2\pi$ & $0.15$ to $151$~Hz\\
Modulation depth $m$ & $0.9$\\
\end{tabular}
\end{ruledtabular}
\end{table}

\section{Operating example}\label{sec:example}

We evaluate an oil-filled capsule in water with the parameters in
Table~\ref{tab:parameters}. The elastic moduli lie in the range compiled for albumin
membranes in Ref.~\cite{PuriThaokar2023}. The viscosities reported there range from about
$10^{-4}$ to 2~Pa\,s\,m, depending on the method. We use values of the order of
$10^{-3}$~Pa\,s\,m, the magnitude of the single effective viscosity obtained there from the
phase lag in an oscillating field. The two separate values in Table~\ref{tab:parameters} are
assumptions of the model. A larger
viscosity lowers the relaxation rates in proportion and requires lower modulation
frequencies. The modulus ratio is that of a homogeneous sheet, and the tension is one tenth of
the shear modulus. Three values of the dilatational viscosity represent separated, nearly
coincident, and coincident rates. The response includes both liquids.

The oscillating amplitudes are 0.32~$\mu$m in degree two and 0.31~$\mu$m in degree four
at the lowest frequency and between 12 and 23~nm at the highest. If the electrodes are
three radii from the center, the peak voltage is 88~V at the mean load and 121~V at its
maximum, and Joule heating raises the temperature by less than 0.1~K if the electrodes stay at
ambient temperature. The oil core is
less polarizable than water. Dielectrophoresis therefore pushes the capsule toward the
field minimum at the center and limits its displacement by gravity to about
1~$\mu$m~\cite{SM}. Ten cycles at each of the 24 modulation frequencies take about four
minutes at one field strength. The second field strength used below doubles the
load, raising the peak voltage to 171~V and the estimated mean temperature
rise to 0.11~K~\cite{SM}.

Noise is stated as the standard deviation of the in-phase and quadrature components
of each amplitude at each frequency. We use 1~nm as the reference. Errors of the rate ratio are
errors of its natural logarithm, multiplied by 100 and stated in percent. Independent
errors of 20~nm at 800 points of the contour give an error of 2.4~nm in the amplitude
of degree two from one image. A fit to 12 images per frequency then reaches 1~nm.

Linearized error propagation then gives standard deviations of 0.3\% in $\mu_s$ and
0.9\% in $\mu_s'$ for separated rates, and 1.5\% and 5.7\% at coincidence. The rate
ratio at coincidence has a standard deviation of 7\%. This value would be 5\% without
tension, and it rises to 11\% and 27\% when the tension reaches 0.3 and 1 times
$G_s$. These values assume independent errors of the two degrees. A correlation of $\pm0.5$
changes 7\% to between 5\% and 9\%. A fit of both degrees to the same evenly sampled contour
gives a correlation of $-0.50$~\cite{SM}.

We fit the tension, both viscosities, and one load scale with the elastic
moduli and load ratio fixed. Table~\ref{tab:errors} gives the effects of errors
in these inputs. A 1\% error in $G_s$ at fixed $c$ passes almost unchanged to
both viscosities. A 1\% overestimate of $c$ at coincidence changes each fitted
viscosity by only 0.2\%, yet raises the inferred rate ratio by about 1\% because
$r_D/r_T=c\mu_s/\mu_s'$.

Thus $c$ must be known independently to resolve a
small difference between the rates~\cite{SM}.

\begin{table}[!tb]
\caption{Error of the fitted viscosities, in percent, caused by an incorrect input or
an omitted effect, for separated and coincident rates. The radius test holds the load
ratio fixed. SVK denotes the Saint Venant--Kirchhoff law.}
\label{tab:errors}
\begin{ruledtabular}
\begin{tabular}{lcccc}
 & \multicolumn{2}{c}{$r_D/r_T=3$} & \multicolumn{2}{c}{$r_D/r_T=1$}\\
 & $\mu_s$ & $\mu_s'$ & $\mu_s$ & $\mu_s'$\\
\colrule
\multicolumn{5}{l}{\textit{Incorrect input}}\\
$G_s$, $+1\%$ & 1.0 & 1.0 & 1.0 & 1.0\\
$c$, $+1\%$ & $-0.2$ & 0.5 & 0.2 & 0.2\\
$|\bar f_2/\bar f_4|$, $-0.3\%$ & 0.3 & 0.6 & $-0.9$ & 5.2\\
Radius, $+1\%$ & 0.0 & 0.0 & 0.0 & 0.0\\
Liquid viscosity, $+10\%$ & 0.0 & 0.0 & 0.0 & $-0.1$\\
\multicolumn{5}{l}{\textit{Omitted effect}}\\
Liquid resistance & 0.1 & 0.3 & $-0.1$ & 0.9\\
Bending, thickness $0.003a$ & 0.0 & 0.1 & $-0.1$ & 0.6\\
Bending, thickness $0.01a$ & 0.3 & 0.9 & $-1.1$ & 6.2\\
\multicolumn{5}{l}{\textit{Finite deformation in a linear fit}}\\
One field strength, SVK & $-0.8$ & $-0.2$ & $-4.5$ & 16.6\\
One field strength, Skalak & $-0.4$ & 0.4 & $-4.1$ & 17.2\\
Two field strengths, SVK & 0.0 & 0.2 & $-0.5$ & 1.9\\
Two field strengths, Skalak & 0.0 & 0.2 & $-0.4$ & 1.9\\
\end{tabular}
\end{ruledtabular}
\end{table}

At a fixed load ratio the radius has little direct effect on this fit. It matters in the drop
calibration because the relative strength of the next even multipole scales as
$a^2$. For the 1\% admixture above, a drop 1\% larger than the capsule changes the
inferred load ratio by about 0.15\%~\cite{SM}. Omitting liquid resistance changes
the dilatational viscosity by less than 1\% at this radius~\cite{SM}. Bending is evaluated for a homogeneous
sheet whose bending relaxes at the shear rate $r_T$. Its stiffness scales with thickness squared at fixed $G_s$. It matters here when
the thickness approaches 1\% of the radius and can then be included.

\section{Finite deformation}\label{sec:finite}

The linear theory applies in the limit of a weak field. In a finite field, the mean
load deforms the capsule and thereby changes its stiffness, its dissipation, and the
load itself in proportion to the capillary number. We calculate this effect with a
finite-strain model of the membrane without liquids~\cite{SM}. Its elastic energy
follows either the Saint Venant--Kirchhoff or the Skalak law with the same
small-strain moduli. The viscous tension of Eq.~\eqref{eq:law} acts in the deformed
configuration, and the electric field is solved on the deformed shape. The model has no
bending stiffness, and such a membrane buckles where a principal tension becomes
negative~\cite{BarthesBiesel2016}. For the modulation depth and permittivities in Table~\ref{tab:parameters}, the load lowers the principal tensions
of a sphere by up to $1.1\,\Cah G_s$ at its maximum. The tension $T_0$ exceeds this value
in the finite-deformation calculations. The tensionless theory describes the
linear limit and does not ensure a taut membrane at finite field.

At $\Cah=0.01$ the mean amplitudes are less than 0.4\% of the radius, and the response per
unit load differs from its linear limit by 1.3\% to 1.4\%. A linear fit nevertheless
overestimates the dilatational viscosity by 17\% at coincidence. The gain
amplifies errors of the model as well as noise. The second harmonic of the modulation frequency
is 0.3\% of the fundamental, so a small second harmonic does not exclude such an error.

\begin{figure}[!tb]
\includegraphics[width=\columnwidth]{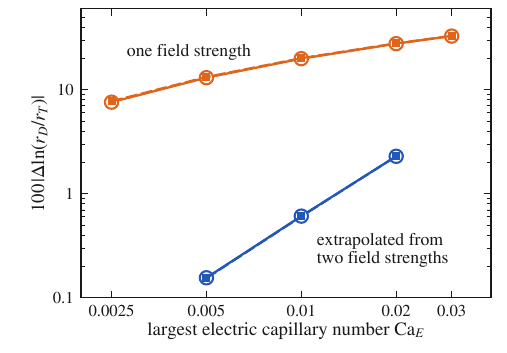}
\caption{Error of the fitted rate ratio caused by finite deformation at coincidence.
Fits to one field strength and to the extrapolation of Eq.~\eqref{eq:extrapolation}
are plotted against the largest capillary number used. The error is the absolute value of the
logarithm of the estimated over the true ratio, times 100. Circles: Saint
Venant--Kirchhoff law; squares: Skalak law.}
\label{fig:deformation}
\end{figure}

Measurements at two field strengths remove the leading error. Let $y(\Cah)$ be the
complex amplitude measured at one modulation frequency. The combination
\begin{equation}
 \frac{2\,y(\Cah)}{\Cah}-\frac{y(2\Cah)}{2\Cah}
\label{eq:extrapolation}
\end{equation}
cancels the error proportional to the capillary number and requires no elastic law.
For capillary numbers of 0.01 and 0.02 it reduces the error of the dilatational
viscosity at coincidence from 17\% to 1.9\% with both laws. For a smooth response the
remaining error is of order $\Cah^2$ (Fig.~\ref{fig:deformation}). Multiplied by the lower capillary number,
Eq.~\eqref{eq:extrapolation} gives an amplitude with 2.1 times the noise of a single
measurement if the errors at the two fields are independent and equal.

\section{Recovery from synthetic records}\label{sec:recovery}

Linearized error propagation assumes small noise and the correct minimum of the
misfit. We test the complete fit with synthetic records. Gaussian noise is added to
the calculated spectra of the example, with 1000 records for each distribution and 500
for each point of a parameter scan. Each record is fitted from 16 random starting
points within a factor of ten of the true viscosities. Among the fits whose load agrees
with the calculated load within 10\%, the one with the smallest misfit is
kept~\cite{SM}. For comparison, we fit one degree with one free load amplitude and the
exact value of the tension.

\begin{figure*}[!tb]
\includegraphics[width=\textwidth]{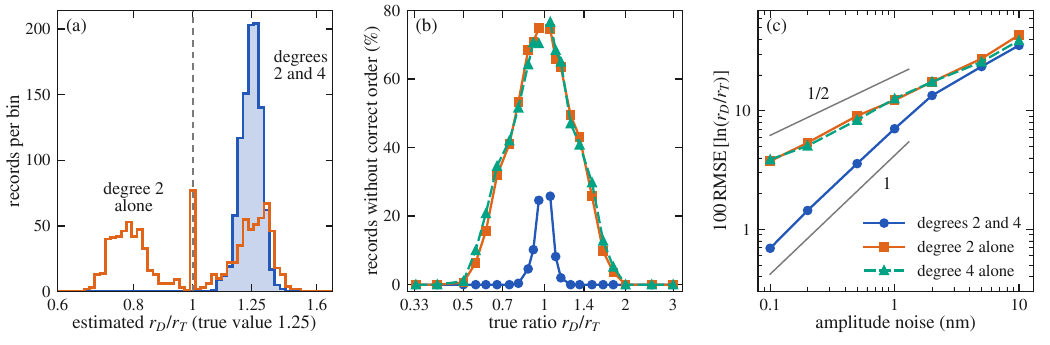}
\caption{Recovery of the rate ratio from linear synthetic records with known moduli.
(a) Distribution of the estimates for a true rate ratio of 1.25 and 1~nm noise; the
dashed line marks coincidence. (b) Fraction of records whose fit does not give the
correct order of the two rates at 1~nm noise; estimates within 0.1\% of coincidence are counted
as incorrect. (c) Root-mean-square error of the logarithm of the rate ratio at coincidence,
times 100, as a function of noise. Gray lines have slopes 1 and 1/2.}
\label{fig:recovery}
\end{figure*}

For linear spectra at 1~nm noise and a rate ratio of 1.25, the pair gives a single distribution around the true value, and
every record yields the correct order of the two rates. One degree gives one group of
estimates on each side of a rate ratio of one and a third group at coincidence
[Fig.~\ref{fig:recovery}(a)]. In the third group, noise makes the spectrum narrower than
a single relaxation, so equal rates give the best fit. In total, 51\% of the records of
degree two do not yield the correct order. In the linear scan, the pair fails to give the correct order
in 10 of 500 records at a ratio of 1.15 and in 23 of 500 at its inverse.
The corresponding 95\% Wilson intervals for the failure probability are
1.1\% to 3.6\% and 3.1\% to 6.8\%. The latter interval includes 5\%. A larger, independent
simulation gives similar failure fractions~\cite{SM}. For one degree the observed failure fraction
falls below 5\% only near a factor of two [Fig.~\ref{fig:recovery}(b)].

The error at coincidence follows the predicted dependence on noise
[Fig.~\ref{fig:recovery}(c)]. Up to about 1~nm it is proportional to the noise for the
pair and to the square root of the noise for one degree. The advantage of the pair
therefore grows as the noise decreases. The errors are 7\% and 12\% at 1~nm, and 0.7\% and
4\% at 0.1~nm.

We also approximate the combined effects of finite deformation and liquid
resistance by applying the nonlinear correction computed without liquids to the
linear spectra with liquids. We keep the moduli and load ratio fixed~\cite{SM}. The records contain the
response at capillary numbers of 0.01 and 0.02 and noise of 0.5~nm at
each field strength. The extrapolation of Eq.~\eqref{eq:extrapolation} turns this into a
noise of 1.0~nm, and the linear model is fitted to the result. At a rate ratio of 1.25,
fewer than 1\% of the records do not yield the correct order. This fraction rises to 7\% and
9\% for the two elastic laws if the noise is 1~nm at each field strength. At coincidence and
0.5~nm, the standard
deviations are 1.5\% for the shear viscosity and 6\% for the dilatational viscosity, and
the mean errors are $-0.4\%$ to $-0.3\%$ and about 2\%, respectively.

\section{Discussion}\label{sec:discussion}

Under a normal load, one mode loses first-order sensitivity to the separation
of the rates at coincidence. The two modes retain it because they weight shear
differently. Tension can mask this small difference. A joint fit accounts
for tension, provided that both the modulus ratio and the load ratio have
been determined independently. Using an incorrect value of $c$ can even reverse the inferred order of
the rates~\cite{SM}.

For the capsule studied here, the amplitudes require nanometer precision
and the load ratio must be calibrated to a few tenths of a percent.
Extrapolating from two field strengths reduces the bias from finite deformation
but increases the noise. The drop calibration of Eq.~\eqref{eq:drop} likewise
needs matched radii, repeated readings, and extrapolation~\cite{SM}. At fixed
capillary number, the error due to a given amplitude noise decreases roughly
as the inverse radius over the range studied~\cite{SM}.

The load requires a permittivity contrast between the core and the outer liquid.
Oil-filled capsules in water provide it, and the field also holds them in place.
Aqueous capsules in oil, such as the albumin capsules of Ref.~\cite{PuriThaokar2023},
experience a normal traction as well. Their core is more polarizable than the oil, so
they need separate positioning and a new calculation of the effect of membrane
capacitance. A capsule
with water on both sides experiences almost no load from a high-frequency carrier. At
lower frequency its membrane becomes charged and carries an electrostatic tension that
depends on the membrane capacitance~\cite{SM}, which adds an unknown to the fit.

Without tension and liquid resistance, the shear shares also weight the two exponentials of a
free relaxation after the field is switched off, so the pair of degrees restores the sensitivity in a release experiment as
well. The modulated field adds phase-sensitive averaging over many cycles.

The membrane law must hold over the measured band. Albumin capsules creep under a
steady load~\cite{PuriThaokar2023}, so the lowest modulation frequency should remain
above the creep rate. The mean shape must also remain stable over the full sweep. The pair of degrees can also test the law itself. For a
normal load on a membrane without tension and with negligible liquid resistance,
Eq.~\eqref{eq:response} is linear in the two complex
compliances, and two calibrated loads give both of them at each frequency:
\begin{equation}
\begin{aligned}
 \frac{1}{G^*}&=\frac{72}{7a^2}\left(\frac{q_2}{f_2}-\frac{q_4}{f_4}\right),\\
 \frac{1}{K^*}&=\frac{4}{7a^2}\left(27\,\frac{q_4}{f_4}-20\,\frac{q_2}{f_2}\right).
\end{aligned}
\label{eq:moduli}
\end{equation}
Equation~\eqref{eq:moduli} makes no assumption about the frequency dependence of the two
moduli.

\section{Conclusion}\label{sec:conclusion}

Under normal electric traction, degrees two and four distinguish the two
surface viscosities to first order even when the membrane rates coincide.
Without tension or liquid resistance, the difference of the logarithms of
the apparent rates measures the logarithm of the rate ratio. Tangential
traction can erase this sensitivity by giving both modes the same shear
weight. The dielectric limit avoids this loss for liquids of unequal permittivity.
With tension and liquid resistance, we fit both spectra using independently
known moduli and a calibrated load ratio. In linear simulations for a
100~$\mu$m oil-filled capsule at~1~nm noise, the pair recovered the correct
order in 98.0\% of records at a rate ratio of 1.15 and 95.4\% at its inverse.
A fitted ratio consistent with one leaves open differences smaller than the
combined uncertainty of the fit and its inputs.

\begin{acknowledgments}
J.~Olszewski acknowledges support from the University of Illinois Chicago
Chancellor's Undergraduate Research Award (CURA).
\end{acknowledgments}

\section*{Author Contributions}

M.~Wu: conceptualization, formal analysis, methodology, supervision,
writing (original draft).
Z.~Liu: formal analysis, investigation, writing (review and editing).
J.~Olszewski: formal analysis, funding acquisition, investigation,
writing (review and editing).
J.~Xu: conceptualization, software, writing (review and editing).

\pagebreak[4]
\section*{Data Availability}

The numerical data and Python code used to generate the figures and tables
and to test the recovery of membrane viscosities are available on
Zenodo (\datadoi)~\cite{Dataset}.

\section*{Conflicts of Interest}

The authors declare no conflicts of interest.

\section*{AI Use Disclosure}

Claude Opus 5.6 and Fable 5.2 (Anthropic, through Claude Code) and GPT-6.2 (OpenAI,
through Codex) assisted with literature verification, code development, numerical
execution, data analysis and provided editorial assistance with the manuscript under the
authors' direction. Deterministic numerical solvers produced the results, and plotting
scripts produced the figures. The authors are responsible for the accuracy, originality
and final content of this work.

\end{document}


\title{Supplemental Material for ``Quadrupolar electrodeformation\\
as a probe of membrane viscosities at coincident relaxation rates''}
\author{Mengren~Wu}
\email{mwu01@stanford.edu}
\affiliation{Department of Mechanical Engineering, Stanford University, Stanford, California 94305, USA}
\author{Zijian~Liu}
\affiliation{Department of Mechanical and Industrial Engineering,
University of Illinois Chicago, Chicago, Illinois 60607, USA}
\author{Julian~Olszewski}
\affiliation{Department of Mechanical and Industrial Engineering,
University of Illinois Chicago, Chicago, Illinois 60607, USA}
\author{Jie~Xu}
\affiliation{Department of Mechanical and Industrial Engineering,
University of Illinois Chicago, Chicago, Illinois 60607, USA}
\maketitle

Symbols have the same meaning as in the article. Equations, figures, and tables of the
article are cited without the letter S.

\section{Electric load}\label{sec:load}

\subsection{Ideal quadrupole}

The undisturbed potential is $-E_0a(r/a)^2P_2(\cos\theta)$. For a carrier of angular
frequency $\omega_c$, continuity of the potential and of the complex displacement at the
sphere gives the complex amplitudes
\begin{equation}
\begin{aligned}
 \phi_{\rm in}&=-E_0a\,A\,(r/a)^2P_2,\\
 \phi_{\rm out}&=-E_0a\left[(r/a)^2+(A-1)(a/r)^3\right]P_2,\\
 A&=\frac{5\tilde\varepsilon_{\rm out}}{2\tilde\varepsilon_{\rm in}
 +3\tilde\varepsilon_{\rm out}},
\end{aligned}
\label{eq:potential}
\end{equation}
where $\tilde\varepsilon_{\rm out}=1+1/(i\Omega)$,
$\tilde\varepsilon_{\rm in}=S+R/(i\Omega)$, and $\Omega$ is the carrier frequency
multiplied by the charge-relaxation time of the outer liquid. Equation~\eqref{eq:potential}
gives the fields $E_n^{\rm out}=(5-3A)P_2$, $E_n^{\rm in}=2AP_2$, and
$E_t=A\,dP_2/d\theta$ at the sphere, in units of $E_0$. The Maxwell traction averaged over
one carrier period, in units of $\varepsilon_{\rm out}E_0^2$, has the normal and tangential
components
\begin{equation}
\begin{aligned}
 t_n&=\tfrac14\left[|E_n^{\rm out}|^2-S|E_n^{\rm in}|^2-(1-S)|E_t|^2\right],\\
 t_t&=\tfrac12\operatorname{Re}\left[(E_n^{\rm out}-SE_n^{\rm in})E_t^*\right].
\end{aligned}
\label{eq:traction}
\end{equation}
We write the traction as the sum of $f_\ell Y_{\ell0}\bm e_r+g_\ell\nabla_sY_{\ell0}$,
where $\nabla_s$ is the gradient on the unit sphere. The products of $P_2$ and its
derivative in Eq.~\eqref{eq:traction} contain only the degrees zero, two, and four. The crossover in Eq.~\eqref{eq:potential}
occurs at $\Omega=(3+2R)/(3+2S)$. At fixed $R,S$ the limit $\Omega\to0$
gives $A=5/(3+2R)$. With $D=(3+2R)^2$ the components are
\begin{equation}
\begin{aligned}
 f_2&=\frac{5\sqrt{5\pi}}{7}\,\frac{4R^2-S-3}{D},&
 g_2&=\frac{10\sqrt{5\pi}}{7}\,\frac{R-S}{D},\\
 f_4&=\frac{60\sqrt{\pi}}{7}\,\frac{R^2-2S+1}{D},&
 g_4&=\frac{30\sqrt{\pi}}{7}\,\frac{R-S}{D}.
\end{aligned}
\label{eq:dcloads}
\end{equation}
In the limit $\Omega\to\infty$, $R$ is replaced by $S$. The tangential
components vanish and the normal loads reduce to Eq.~(4).
Near a zero of either load the finite-frequency tractions must be checked
before taking their ratio. In the operating
example $\Omega=44.5$, and the tangential components are smaller than the normal ones by a
factor of $10^{5}$.

\subsection{Loss of sensitivity}

With a tangential traction, the response of a membrane without tension and liquids is
\begin{equation}
 q_\ell=\frac{a^2}{4}\left[\frac{s_\ell(f_\ell+2g_\ell)}{G^*}+\frac{f_\ell}{K^*}\right].
\label{eq:tangential}
\end{equation}
According to Eq.~\eqref{eq:tangential}, the shear share is
$c\sigma_\ell/(1+c\sigma_\ell)$ with $\sigma_\ell=s_\ell(1+2g_\ell/f_\ell)$. The two shares
are equal when $\sigma_2=\sigma_4$. This condition does not depend on $c$. For the loads of
Eq.~\eqref{eq:dcloads} it reads
\begin{equation}
\begin{split}
 &30S^2-(13R^2+28R+19)S\\
 &\quad+4R^4+4R^3+R^2+24R-3=0.
\end{split}
\label{eq:failure}
\end{equation}
The curve in Fig.~3(a) starts at $(R,S)=(0.124,0)$, passes through its tip
at $(1.036,1.032)$, and ends at $(0,0.764)$. On the line $R=S$ the left side of
Eq.~\eqref{eq:failure} equals $(S-1)^3(4S+3)$, which vanishes only at $S=1$.

\subsection{Imperfect quadrupole}

\begin{table}[!tb]
\caption{Relative change of the load ratio $\bar f_2/\bar f_4$ caused by imperfections of
the field for an oil core in water.}
\label{tab:loadratio}
\begin{ruledtabular}
\begin{tabular}{lc}
Imperfection & Change (\%)\\
\colrule
Permittivity ratio $S$ larger by 10\% & 0.58\\
Next even multipole, $b=0.01$ & 8.1\\
Next even multipole, $b=-0.01$ & $-7.9$\\
Displacement along the axis by $0.05a$ & $-0.60$\\
Displacement along the axis by $0.011a$ & $-0.03$\\
\end{tabular}
\end{ruledtabular}
\end{table}

The traction is quadratic in the field, so an additional multipole changes the two loads
in first order through its product with the quadrupole. Table~\ref{tab:loadratio} lists the
change of the load ratio for the operating example. An admixture of the next even
multipole, $b(r/a)^4P_4$ added to $(r/a)^2P_2$, has the largest effect. A displacement of
the capsule along the axis adds a uniform field and changes the ratio only in second
order. In a fixed electrode geometry $b$ scales as the radius squared.
At $b=0.01$ a 1\% increase in radius replaces $b$ by $0.01(1.01)^2$.
Projection of the resulting traction increases the magnitude of the load
ratio by 0.15\%.

\section{Response of the membrane and the liquids}\label{sec:response}

The displacement of degree $\ell$ is
$q_\ell Y_{\ell0}\bm e_r+w_\ell\nabla_sY_{\ell0}$. With $\Lambda=\ell(\ell+1)$, the balance
of forces on the membrane is
\begin{equation}
\begin{split}
 \bigg[&G^*\begin{pmatrix}0&0\\0&\Lambda(\Lambda-2)\end{pmatrix}
 +K^*\begin{pmatrix}4&-2\Lambda\\-2\Lambda&\Lambda^2\end{pmatrix}
 +i\omega\bm R_\ell\\
 &+T_0\begin{pmatrix}\Lambda-2&0\\0&0\end{pmatrix}\bigg]
 \begin{pmatrix}q_\ell\\w_\ell\end{pmatrix}
 =a^2\begin{pmatrix}f_\ell\\\Lambda g_\ell\end{pmatrix}.
\end{split}
\label{eq:balance}
\end{equation}
The first two matrices follow from the deviatoric part and the trace of the surface strain.
The trace is $(2q_\ell-\Lambda w_\ell)Y_{\ell0}/a$. The tension acts on the change of
surface area at constant volume. For $\bm R_\ell=0$ and $g_\ell=0$, elimination of $w_\ell$
gives Eq.~(3).

The matrix $\bm R_\ell$ describes the resistance of the liquids. It follows from the
unsteady Stokes equations with continuous velocity at the membrane:
\begin{equation}
\begin{split}
 \bm R_\ell={}&a\,\eta_{\rm in}\,\bm Q(\ell,H_{\rm in},z_{\rm in})\\
 &-a\,\eta_{\rm out}\,\bm Q(-\ell-1,H_{\rm out},z_{\rm out}),
\end{split}
\label{eq:resistance}
\end{equation}
where $z^2=i\omega\rho a^2/\eta$ is evaluated with the viscosity $\eta$ and the density
$\rho$ of each liquid and
\begin{equation}
\begin{aligned}
 Q_{11}&=\frac{(n+1)H+z^2}{n}-4,\\
 Q_{12}&=Q_{21}=\Lambda\left(2-\frac Hn\right),\qquad Q_{22}=\Lambda(H-2),\\
 H_{\rm in}&=\frac{z\,I_{\ell+1/2}(z)}{I_{\ell+3/2}(z)},\qquad
 H_{\rm out}=-\frac{z\,K_{\ell+1/2}(z)}{K_{\ell-1/2}(z)}
\end{aligned}
\label{eq:qmatrix}
\end{equation}
are the elements of $\bm Q(n,H,z)$. Here $I_\nu$ and $K_\nu$ are modified Bessel
functions. Without inertia, $H_{\rm in}=2\ell+3$, $H_{\rm out}=1-2\ell$, and $z=0$ in
Eq.~\eqref{eq:qmatrix}.

Bending of a homogeneous sheet of thickness $h$ adds the normal stiffness
$\kappa_b(\Lambda-2)(\Lambda-1-\nu_s)/a^2$ to the first diagonal element of
Eq.~\eqref{eq:balance}, with the bending modulus $\kappa_b=G_sh^2/3$ and the surface
Poisson ratio $\nu_s=(c-1)/(c+1)$. In the viscoelastic case $\kappa_b$ is multiplied by
$1+i\omega\mu_s/G_s$.

\begin{figure*}[!tb]
\includegraphics[width=\textwidth]{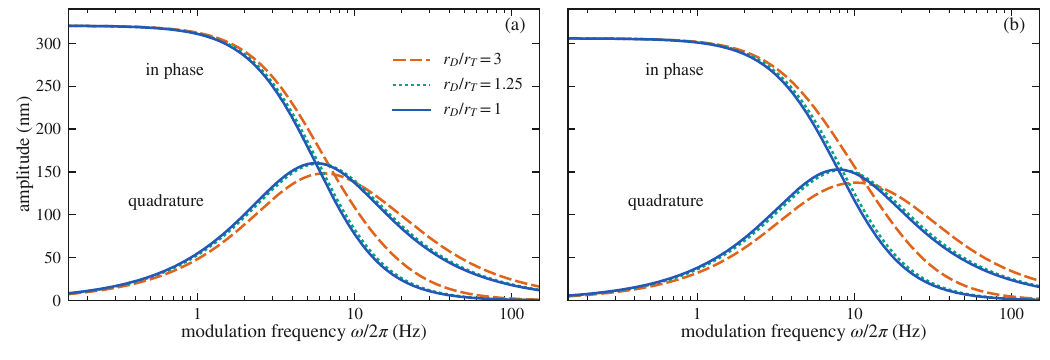}
\caption{Amplitudes of (a) degree two and (b) degree four in phase and in quadrature with
the load for the operating example at $\Cah=0.01$ and $m=0.9$. The amplitude of degree two, whose
load is negative, is multiplied by $-1$, and the quadrature component is plotted as a positive
lag.}
\label{fig:spectra}
\end{figure*}

The calculated amplitudes for the three cases of the operating example are shown in
Fig.~\ref{fig:spectra}.

\section{Sensitivity near coincidence}\label{sec:sensitivity}

\subsection{One degree}

Let $\delta=\ln(r_D/r_T)$ and $g(\omega;r)=1/(1+i\omega/r)$. An expansion of
Eq.~(6) about the apparent rate of Eq.~(7) gives
\begin{equation}
\begin{split}
 \frac{q_\ell(\omega)}{q_\ell(0)}={}&g+\frac{p_\ell(1-p_\ell)}2\,\delta^2g''\\
 &+\frac{p_\ell(1-p_\ell)(2p_\ell-1)}6\,\delta^3g'''+O(\delta^4),
\end{split}
\label{eq:expansion}
\end{equation}
where $g$ is evaluated at $r_\ell$ and primes denote derivatives with respect to $\ln r$.
In Eq.~\eqref{eq:expansion} the first odd term is cubic. At $p_\ell=1/2$
all odd terms vanish. A single relaxation fitted over a finite band can
shift from Eq.~(7) by $O(\delta^2)$.

For Fig.~2(b) we impose $\delta$ on a fit to coincident
spectra and minimize the complex residual over a common rate scale and
one real amplitude per degree. We divide its norm by the norm of the
spectra. For $c=3$ and the loads on an oil core in water, the leading
terms are $0.025\,\delta^2$ for degree two alone and $0.0081\,|\delta|$ for
the pair. They apply near zero for the 24 frequencies spaced evenly on a
logarithmic scale over three decades about the common rate. At
$\delta=\ln 1.25$ the paired misfit is 0.00232, about 28\% above the
linear estimate.

\subsection{Error gain}

Noise with the standard deviation $\sigma$ on the in-phase and quadrature components
produces the standard deviation $\sigma/(1.20\,|A_\ell|)$ of $\ln r_\ell$ for this set of
frequencies when the low-frequency amplitude $A_\ell$ is fitted as well. Assuming independent errors across
degrees, Eq.~(8) gives
\begin{equation}
 \operatorname{SD}\left[\ln\frac{r_D}{r_T}\right]
 =\frac{\sigma}{1.20}\,\frac{\left(A_2^{-2}+A_4^{-2}\right)^{1/2}}{|p_2-p_4|}.
\label{eq:sd}
\end{equation}
Division by $\sigma/[1.20(A_2^2+A_4^2)^{1/2}]$ gives the error gain of
Eq.~(10). For the operating example with zero tension and one free load amplitude
per degree, Eq.~\eqref{eq:sd} yields
5.6\% at $\sigma=1$~nm, in agreement with the calculation that includes the liquids. A known
load ratio reduces this value to 5.2\%, even if the tension is fitted
(Table~\ref{tab:tension}).

Other pairs of degrees behave similarly. For $c=3$ the difference between the shear shares
of degree two and degrees three, four, and six is 0.036, 0.049, and 0.059. It approaches
0.068 for high degrees.

A release from a static deformation has the same shear shares. After the load is
removed, the amplitude relaxes as $p_\ell e^{-r_Tt}+(1-p_\ell)e^{-r_Dt}$ with the shares of
Eq.~(6). At the common rate $r$ we compare 48 real readings of the release per
degree with 24 complex frequency readings at equal noise per component.

We fit a free amplitude per degree. Among durations $rT=2$ to 8 in steps
of 0.25, the release sampled at $t=jT/48$ ($j=1,\ldots,48$) is most
sensitive at $rT=2$. It is 1.17 times as sensitive as the 24 frequencies.

\subsection{Membranes with one infinite viscosity}

For independently variable loads at positive frequencies the membrane
model with zero tension has two more limiting solutions at coincidence. A membrane with an infinite dilatational viscosity gives the same spectra when
its loads are larger by the factors $1+1/(cs_\ell)$, which are 1.22 and 1.30 for $c=3$. A
membrane with an infinite shear viscosity requires the factors $1+cs_\ell$, which are 5.5
and 4.3. With the calculated loads as the true values,
a window admitting deviations of at most 10\% per degree excludes both
solutions for $1/15<c<9$. Both factors fit inside the window for infinite
shear viscosity at $c\le 1/15$ and for infinite dilatational viscosity at $c\ge9$. This test concerns the two limiting
solutions without tension or liquid resistance.

\begin{table}[b]
\caption{Standard deviation of the logarithm of the fitted rate ratio, times 100, at 1~nm noise
as a function of the membrane tension. The load ratio is known, and the tension is fitted.}
\label{tab:tension}
\begin{ruledtabular}
\begin{tabular}{lccc}
$T_0/G_s$ & $r_D/r_T=3$ & $r_D/r_T=1.25$ & $r_D/r_T=1$\\
\colrule
0 & 0.8 & 3.0 & 5.2\\
0.01 & 0.9 & 3.1 & 5.4\\
0.03 & 0.9 & 3.3 & 5.8\\
0.1 & 1.1 & 4.0 & 7.2\\
0.3 & 1.5 & 6.1 & 11.3\\
1 & 3.3 & 14.7 & 26.8\\
\end{tabular}
\end{ruledtabular}
\end{table}

\subsection{Tension}

For given moduli and loads known up to a common factor $F$, the
static amplitudes are proportional to $F/(k_\ell+(\Lambda-2)T_0)$.
At coincidence and without liquids the high-frequency coefficients
are proportional to $F(s_\ell/\mu_s+1/\mu_s')$. Static amplitudes and
high-frequency coefficients determine the two single relaxations
locally. If $c$ is unknown, a change in $c$ can therefore be offset to
first order by changes in $F$ and $T_0$ that preserve both static
amplitudes, with both viscosities scaled in proportion to $F$. The
inferred rate ratio then changes in proportion to $c$. This local
ambiguity need not persist at higher orders.

For both tests below we use the normal loads of Eq.~(4)
and include both liquids. First we take the coincident viscosity
values of Table~I, but set $c=7/3$. The true rate
ratio is $7/9$. Fitting the noiseless spectra with $c=3$ gives a ratio
of 1.107 and raises the fitted load by 4.6\%. The root-mean-square residual
per real component is 0.29~nm. The inferred order is wrong even though
the load passes the 10\% test.

In a separate test with $c=3$ and coincident rates, fitting the spectra
at $T_0=0.001G_s$ with zero tension gives an error in $\mu_s'$ of
$-6.65\%$ with independent loads and $-0.49\%$ with a common scale.
The bias depends on which amplitudes are fitted.

The precision of the rate ratio decreases as the tension increases
(Table~\ref{tab:tension}). If the tension is known instead and each degree has a free load
amplitude, the standard deviation at coincidence is 7.7\% for the tension of the operating
example. An error of $0.001G_s$ in the assumed tension then changes $\mu_s$ by $-0.7\%$ and
$\mu_s'$ by 4.1\%.

\par\vspace{0pt plus 3\baselineskip}

\newskip\smSavedFloatSep
\smSavedFloatSep=\textfloatsep
\setlength{\textfloatsep}{15pt plus 1pt minus 1pt}
\section{Operating conditions}\label{sec:operation}

\subsection{Voltage, position, and heating}

The two caps and the ring of the electrodes follow equipotential surfaces of the
quadrupolar field, with vertices at $3a$ from the center. Their potential difference has
the peak value $13.5\,aE_0$ for a steady carrier. The peak voltages are 88~V at the mean
load and 121~V at the maximum load for $\Cah=0.01$, and 124~V and 171~V for $\Cah=0.02$.

The dielectrophoretic force on the capsule is linear in its displacement from the center.
Its stiffness is $8\pi\Cah G_s|\beta|$ along the axis and one fourth of this value
perpendicular to it, where $\beta=(S-1)/(S+2)$. The axial stiffness is 3.6~mN/m. With a
vertical axis, a density difference of 10~kg/m$^3$ displaces the capsule by 0.11~$\mu$m at
the mean load. The displacement would reach 1.1~$\mu$m if the load remained at its minimum.
A modulation depth below one keeps the restoring stiffness positive.
These static estimates do not test stability under modulation.

Joule heating is estimated from steady conduction out of a sphere of radius $3a$, whose surface
is held at ambient temperature, with the thermal conductivity of water, 0.6~W/(m\,K), and a uniform source equal to the mean power
density in the sphere. The temperature at the center rises by 0.06~K for $\Cah=0.01$ and by
0.11~K for $\Cah=0.02$. If the sphere were surrounded by unbounded water instead, these values
would be three times as large.

\subsection{Noise of the amplitudes}

For independent point errors, a least-squares fit of the degrees zero to four to $N$ points of the contour reduces the
error of a point by a factor that scales as $N^{-1/2}$. For $N=800$ the factors are 0.12
for degree two and 0.11 for degree four. Independent errors of 20~nm thus give errors of
2.4~nm and 2.2~nm. The in-phase and quadrature components from $n$ images spread evenly
over a cycle have the error of one image multiplied by $(2/n)^{1/2}$, so 12 images give
1~nm. Reaching 0.5~nm under the same independent-noise model takes
about 48 images per frequency at each field strength. Two sweeps of ten
cycles per frequency take 8.5~min before settling and calibration.

The two amplitudes come from the same contour, and even sampling in the polar angle gives their
errors a correlation of $-0.50$. With this correlation and the errors of 12 images, the standard
deviation of the rate ratio at coincidence is 4.8\%, compared with 7.2\% for independent errors
of 1~nm. The article uses independent errors as the reference.

The bare drop must be measured in the quasistatic limit. A frequency
sweep toward zero should show a constant ratio and negligible relative
phase lag before Eq.~(11) is used. For an assumed interfacial tension of
30~mN/m, the low-frequency amplitudes of the drop in the field of the operating example are
0.21~$\mu$m and 0.08~$\mu$m. One reading with 1~nm noise then gives the load ratio with a standard
deviation of 1.4\%, and the mean of 21 independent readings reaches 0.3\%. At this field, however, the calculated
static shape of the drop shows that finite deformation changes the ratio of its amplitudes by $-0.8\%$, which would change the fitted
$\mu_s'$ at coincidence by 12\%. The extrapolation of Eq.~(12) from $\Cah=0.01$ and 0.02
reduces this change of the ratio to $-0.03\%$. It also increases the noise, and an accuracy of 0.3\% then requires about 90
readings at each field strength.

\subsection{Radius}

At fixed capillary number and surface properties, the amplitudes scale
approximately with the radius while liquid resistance is small. Table~\ref{tab:radius}
holds the capsule centered and the load ratio fixed. With fixed density
contrast, gravitational displacement relative to the radius instead grows
as $a^2$ because the force grows as $a^3$ at fixed trap stiffness. Larger
capsules may therefore need density matching or position control.

\begin{table}[b]
\caption{Dependence on the capsule radius for coincident rates at $\Cah=0.01$: standard
deviation of the logarithm of the rate ratio, times 100, at 1~nm noise, largest oscillatory Reynolds number $\rho a^2\omega/\eta$ of
the water, and error of $\mu_s'$ if the inertia or the entire resistance of the liquids is
omitted.}
\label{tab:radius}
\begin{ruledtabular}
\begin{tabular}{lcccc}
$a$ ($\mu$m) & SD (\%) & Reynolds & Inertia (\%) & Liquids (\%)\\
\colrule
50 & 14.3 & 2.4 & 0.0 & 0.4\\
100 & 7.2 & 9.5 & 0.0 & 0.9\\
200 & 3.6 & 38 & $-0.1$ & 1.6\\
500 & 1.4 & 237 & $-0.5$ & 2.7\\
\end{tabular}
\end{ruledtabular}
\end{table}

\subsection{Charging of the membrane}

A thin membrane with the capacitance $C_m$ per area supports a voltage $V_m$. The field in
the membrane adds a compressive tension, which is $C_mV_m^2$ for an incompressible material
and half of this value for a fixed membrane thickness. For an insulating core, almost no
current crosses the membrane and $V_m$ is small. With the larger value of the tension, the
loads on the oil core change by at most 0.9\%, 0.09\%, and 0.01\% for
$aC_m/\varepsilon_{\rm out}=1$, 10, and 100. These values are relative to the largest load
component. They are the maxima over values of $\Omega$ between $10^{-4}$ and $10^4$ and three
membrane conductances for a core that does not conduct. With a weakly conducting core, the loads can change strongly at low
frequency. The charging range also depends on membrane capacitance.

The normal load ratio controls the calibration with a bare drop for
$S=1/40$ when tangential forces are negligible.

At the carrier frequency of the
operating example and with the same tension, a membrane that does not conduct changes this ratio by $-1.1\%$, $-0.12\%$,
and $-0.012\%$ for the same three capacitances. If the ratio of the drop is used without a
correction, the fitted $\mu_s'$ at coincidence has an error of $-10.9\%$, $-1.6\%$, and
$-0.2\%$. The change of the ratio is below 0.3\% for $aC_m/\varepsilon_{\rm out}>3.9$. A membrane
of thickness $0.01a$ meets this condition if its permittivity exceeds $3.1\varepsilon_0$.
At that thickness bending matters separately (Table~II).
The viscosity errors include the tangential traction. They cannot be read
from the change of the normal load ratio alone. The capacitance threshold
must be recalculated for other liquids or a different electrostatic tension.

For a conducting core below its charging frequency, the electrostatic tension dominates.
With $R=2$ and $S=1$, even the smaller value increases the largest load component by factors
of 2.7, 11, and 93 for the same three capacitances.

\begin{table}[tb]
\caption{Errors of the fitted viscosities caused by finite deformation, in percent. SVK:
Saint Venant--Kirchhoff law. The last five rows use the extrapolation from $\Cah$ and
$2\Cah$.}
\label{tab:finite}
\begin{ruledtabular}
\begin{tabular}{llcccc}
 & & \multicolumn{2}{c}{SVK} & \multicolumn{2}{c}{Skalak}\\
$r_D/r_T$ & $\Cah$ & $\mu_s$ & $\mu_s'$ & $\mu_s$ & $\mu_s'$\\
\colrule
3 & 0.01 & $-0.8$ & $-0.2$ & $-0.4$ & 0.4\\
1.25 & 0.01 & $-8.5$ & 36.4 & $-8.1$ & 37.3\\
1 & 0.0025 & $-1.7$ & 6.1 & $-1.6$ & 6.3\\
1 & 0.005 & $-2.9$ & 10.7 & $-2.7$ & 11.1\\
1 & 0.01 & $-4.5$ & 16.6 & $-4.1$ & 17.2\\
1 & 0.02 & $-6.5$ & 23.4 & $-5.8$ & 24.6\\
1 & 0.03 & $-8.0$ & 27.7 & $-6.9$ & 29.5\\
\colrule
3 & 0.01, 0.02 & 0.02 & 0.16 & 0.05 & 0.19\\
1.25 & 0.01, 0.02 & $-0.23$ & 0.96 & $-0.19$ & 0.93\\
1 & 0.0025, 0.005 & $-0.03$ & 0.13 & $-0.03$ & 0.13\\
1 & 0.005, 0.01 & $-0.12$ & 0.49 & $-0.11$ & 0.50\\
1 & 0.01, 0.02 & $-0.45$ & 1.86 & $-0.42$ & 1.89\\
\end{tabular}
\end{ruledtabular}
\end{table}

\begin{table*}[tb]
\caption{Fits to 1000 synthetic records for each entry: mean and standard deviation of the
viscosities relative to their true values, standard deviation of the logarithm of the rate
ratio, and fraction of records that do not give the correct order of the rates. The noise
refers to each field strength. Two field strengths are $\Cah=0.01$ and 0.02 with the
finite-deformation response.}
\label{tab:recovery}
\begin{ruledtabular}
\begin{tabular}{llcccccc}
$r_D/r_T$ & Data & Noise (nm) & Mean $\mu_s$ & Mean $\mu_s'$ & SD $\mu_s$, $\mu_s'$ (\%) &
SD $\ln(r_D/r_T)$ (\%) & No order (\%)\\
\colrule
3 & Degrees 2 and 4 & 1 & 1.000 & 1.000 & 0.3, 0.9 & 1.1 & 0\\
 & Degree 2 & 1 & 1.000 & 1.000 & 0.4, 1.5 & 1.7 & 0\\
 & Degree 4 & 1 & 1.000 & 1.000 & 0.5, 1.1 & 1.5 & 0\\
 & Two field strengths, SVK & 0.5 & 1.000 & 1.002 & 0.4, 0.9 & 1.1 & 0\\
 & Two field strengths, Skalak & 0.5 & 1.000 & 1.002 & 0.3, 0.9 & 1.1 & 0\\
\colrule
1.25 & Degrees 2 and 4 & 1 & 0.999 & 1.003 & 0.9, 3.1 & 3.9 & 0\\
 & Degree 2 & 1 & 0.962 & 1.216 & 4.1, 23 & 23 & 50.9\\
 & Degree 4 & 1 & 0.951 & 1.210 & 5.1, 22 & 23 & 52.5\\
 & Two field strengths, SVK & 0.5 & 0.997 & 1.013 & 1.1, 4.2 & 5.0 & 0.5\\
 & Two field strengths, Skalak & 0.5 & 0.997 & 1.014 & 1.0, 3.9 & 4.8 & 0.2\\
 & Two field strengths, SVK & 1 & 0.994 & 1.033 & 2.7, 12 & 13 & 7.0\\
 & Two field strengths, Skalak & 1 & 0.992 & 1.042 & 2.8, 12 & 14 & 9.2\\
\colrule
1 & Degrees 2 and 4 & 1 & 1.000 & 1.002 & 1.4, 5.6 & 7.0 & $\cdots$\\
 & Degree 2 & 1 & 1.001 & 1.003 & 2.2, 10 & 12 & $\cdots$\\
 & Degree 4 & 1 & 1.000 & 1.006 & 2.7, 9.3 & 12 & $\cdots$\\
 & Two field strengths, SVK & 0.5 & 0.996 & 1.021 & 1.4, 5.6 & 6.9 & $\cdots$\\
 & Two field strengths, Skalak & 0.5 & 0.997 & 1.017 & 1.5, 5.9 & 7.3 & $\cdots$\\
 & Two field strengths, SVK & 1 & 0.997 & 1.022 & 2.7, 11 & 13 & $\cdots$\\
 & Two field strengths, Skalak & 1 & 0.996 & 1.027 & 2.7, 11 & 13 & $\cdots$\\
\end{tabular}
\end{ruledtabular}
\end{table*}

\textfloatsep=\smSavedFloatSep
\section{Finite deformation}\label{sec:finite}

\subsection{Model}

A material point at the polar angle $\theta$ moves to
$a\zeta[(1+u)\bm e_r+v\bm e_\theta]$. The functions $u=\sum x_\ell Y_{\ell0}$ and
$v=\sum y_\ell\,dY_{\ell0}/d\theta$ contain the degrees 2, 4, 6, and 8, and the scale factor
$\zeta$ keeps the enclosed volume constant. With the principal Green--Lagrange strains
$E_1$ and $E_2$, $I_1=2(E_1+E_2)$, and $I_2=I_1+4E_1E_2$, the energies per undeformed area
are
\begin{equation}
\begin{aligned}
 W_{\rm SVK}&=\frac{G_s}2\left[(E_1-E_2)^2+c(E_1+E_2)^2\right],\\
 W_{\rm Sk}&=\frac{G_s}4\left[I_1^2+2I_1-2I_2+\frac{c-1}2I_2^2\right]
\end{aligned}
\label{eq:energies}
\end{equation}
for the Saint Venant--Kirchhoff and the Skalak law. Both energies in
Eq.~\eqref{eq:energies} have the small-strain moduli $G_s$ and $cG_s$. The tension
contributes $T_0$ times the deformed area. The dissipation per deformed area is
$\mu_s(\dot\epsilon_1-\dot\epsilon_2)^2+\mu_s'(\dot\epsilon_1+\dot\epsilon_2)^2$ with the
logarithmic strain rates $\dot\epsilon_1$ and $\dot\epsilon_2$. The electric field
of two perfect dielectrics is expanded in Legendre functions up to degree 12 and matched on
the deformed shape. Its traction enters as a generalized force $\bm F(\bm x)$ through the
virtual work, where $\bm x$ contains the coefficients $x_\ell$ and $y_\ell$. The state obeys
\begin{equation}
 \bm M(\bm x)\dot{\bm x}+\frac{\partial U}{\partial\bm x}
 =\Cah\,\bm F(\bm x)(1+m\cos\omega t),
\label{eq:finite}
\end{equation}
where $\bm M$ is the dissipation matrix and $U$ the total membrane energy, in units of $G_s$
and $a$. We solve Eq.~\eqref{eq:finite} for the periodic state by a fixed-point iteration in
the frequency domain with eight times per period and a relative tolerance of $10^{-10}$. The
output is the fundamental component of the amplitudes of the outline $r(\theta)$ in
spherical harmonics.

\subsection{Error of a linear fit}

Table~\ref{tab:finite} gives errors of a linear fit without liquids. At a
rate ratio of 1.25 both laws reverse the order in a single field.
Extrapolation by Eq.~(12) keeps all errors below 2\%.

\section{Fits to synthetic records}\label{sec:fits}

We fix the elastic moduli. We fit both log viscosities, one load scale
and, for the pair with known load ratio, the tension. For one degree we fix
the tension at its true value. We eliminate the load scale
analytically~\cite{GolubPereyra1973} and use Levenberg--Marquardt with
analytical derivatives. The 16 starts are log-uniform within a factor of
ten of each true viscosity and uniform in tension from zero to $G_s$.
An experiment would need independent starting estimates. We minimize
the residual among fits within 10\% of the calculated load. This extra
constraint concerns the absolute scale.

\begin{table}[tb]
\caption{Largest relative difference between the numerical model and independent
calculations.}
\label{tab:checks}
\begin{ruledtabular}
\begin{tabular}{lc}
Quantity & Difference\\
\colrule
Loads of Eq.~\eqref{eq:dcloads}, quadrature & $3\times10^{-13}$\\
Loads from the virtual work at zero deformation & $2\times10^{-13}$\\
Failure curve, Eq.~\eqref{eq:failure} & $4\times10^{-15}$\\
Elastic and viscous matrices & $2\times10^{-14}$\\
Resistance of the liquids, Eq.~\eqref{eq:resistance} & $4\times10^{-15}$\\
Resistance without inertia, Ref.~\cite{KuriabovaLevine2008} & $5\times10^{-16}$\\
Response, direct solution of Eq.~\eqref{eq:balance} & $1\times10^{-14}$\\
Response with tension, Eq.~(3) & $2\times10^{-15}$\\
Derivatives used in the fits, finite differences & $3\times10^{-8}$\\
Complex moduli, Eq.~(13) & $6\times10^{-15}$\\
Periodic state, integration in time & $2\times10^{-10}$\\
Periodic state in a weak field, linear model & $1\times10^{-5}$\\
\end{tabular}
\end{ruledtabular}
\end{table}

At each frequency and degree we multiply the linear response with liquids
by the ratio of the nonlinear and linear responses without liquids.
This approximation omits changes in liquid resistance due to deformation.

For the linear records, the standard deviations of the pair
at 1~nm noise agree with linearized error propagation within 5\% (Table~\ref{tab:recovery}). At a rate ratio of 1.25,
the noise-free spectrum of degree two has a second minimum at $0.92\mu_s$ and $1.45\mu_s'$
with a relative misfit of $1.7\times10^{-4}$. In 7\% of the records, the fit of degree two
returns equal rates within 0.1\%. The noise then makes the spectrum narrower than a single
relaxation, and equal rates give the smallest misfit. At coincidence this occurs in half of
the records. In the order scan a record fails if its fitted log rate ratio has the
wrong sign or magnitude below~0.001. Each interval in
Sec.~VI is a pointwise binomial score interval for
the corresponding simulated condition.

As a check on sampling, we repeated the linear calculation with normal
dielectric loads, a separate solver fitting the load explicitly, and fresh
noise. At 1~nm, 90 of 4000 fits failed at 1.15 and 141 of 4000 at its
inverse. The respective 95\% intervals are 1.8\% to 2.8\% and 3.0\% to
4.1\%. These runs are separate from Fig.~5(b).

\vspace*{1.66\baselineskip}
\section{Numerical checks}\label{sec:checks}

Table~\ref{tab:checks} compares independent calculations. We integrated
loads for 200 random pairs of $R,S$ from $10^{-3}$ to $10^3$, differentiated
the velocity fields for the resistance and checked its inertialess limit
against Ref.~\cite{KuriabovaLevine2008}. Direct integration of
Eq.~\eqref{eq:finite} covered five periods. Extending the shape to degree
10 changed amplitudes by a relative amount of $3\times10^{-6}$.
\par